# Automated Static Angle Modulated Port Configuration for RapidArc Dynamic Planning in Lung Radiotherapy

Dongrong Yang[1,4], Weikang Ai[1], Yibo Xie[1], Trey Mullikin[1], Taoran Li[2,3], Qiuwen Wu[1], Q. Jackie Wu[1], Yang Sheng[1]

[1] Department of Radiation Oncology, Duke University Medical Center, Durham, NC, US

[2] Department of Radiation Oncology, Perelman School of Medicine, University of Pennsylvania, Philadelphia, Pennsylvania, US

[3] Department of Medical Affairs, Varian Medical Systems, US

[4] Department of Radiation Oncology, Stanford University, Stanford, CA, USA

## Abstract

### Background:

The novel treatment delivery technique RapidArc Dynamic (RAD), which combines rotational delivery with static angle–modulated ports (STAMPs), offers strong potential for advanced planning and improved plan quality. However, a major challenge in clinical implementation is determining the optimal configuration of STAMPs.

### Purpose:

This study aims to develop an automated framework for optimal STAMPs selection for lung radiation therapy.

### Methods:

A STAMP dose factor (SDF) was defined for each candidate port direction. The SDF was computed by integrating dose contributions to the target volume, organs at risk (OARs), and surrounding normal tissues along the beam path. To account for the combined effects of multiple STAMPs, an additional repulsive angular regularization term was introduced to quantify STAMP angular dispersion. By summing the SDF and the dispersion term, a multi-port loss (MPL) function was obtained for each multi-STAMP configuration. The optimal STAMP angle set was then determined by minimizing the MPL using a greedy optimization algorithm. Twenty-one lung cancer patients treated with volumetric modulated arc therapy (VMAT, 15-case) or intensity modulated radiation therapy (IMRT, 6-case) were included under IRB approval. RAD plans were generated using a single full arc integrated with seven STAMPs corresponding to the optimized configurations for 2Gy/30Fx, together with equal spaced STAMP and manually selected STAMP plans as comparison. Plan quality was evaluated against clinically approved plans at key dosimetric endpoints.

### Results:

RAD plans generated with optimized STAMP configurations under the balanced-dominance setting demonstrated improved target conformity compared with clinical plans, with a lower conformity index of 1.03 versus 1.06. RAD plans also achieved comparable or improved organ-at-risk sparing, including significant reductions in lung V20 Gy (21.31% vs. 22.41%, $p < 0.05$) and heart V5 Gy (25.72% vs. 28.60%, $p < 0.05$). In addition, balanced RAD plans required fewer monitor units (687.52 vs. 761.03 MU) and had significantly shorter delivery times (140.73 s vs. 212.40 s, $p < 0.05$), indicating improved delivery efficiency while maintaining dosimetric quality.

**Conclusion:**

An automated STAMP configuration framework for RAD lung planning is proposed. This approach streamlines the RAD planning workflow and demonstrates dosimetric improvement compared with conventional IMRT/VMAT plans.

# 1. Introduction

Lung cancer remains a leading cause of cancer-related mortality worldwide, with radiation therapy serving as a primary treatment modality for both curative and palliative intents[1, 2]. The precise delivery of radiation to thoracic targets is uniquely challenging due to the close proximity of critical organs at risk (OARs), such as the heart, spinal cord, and healthy lung tissue[3-5]. Over the past two decades, intensity-modulated radiation therapy (IMRT) and volumetric modulated arc therapy (VMAT) have become the standard of care in radiation oncology. VMAT revolutionized treatment delivery by allowing simultaneous variation of gantry rotation speed, treatment aperture shape, and dose rate, offering advantages over conventional IMRT such as shorter treatment times and reduced monitor units (MU). However, in complex clinical geometries, conventional VMAT may still struggle to generate sharp dose gradients or adequately limit low-dose exposure to surrounding healthy tissues[6, 7].

To overcome the inherent limitations of standalone VMAT and IMRT, hybrid techniques combining static fields with dynamic arcs have been explored[8-13]. These hybrid approaches aim to balance the highly conformal target dose and delivery efficiency of VMAT with the superior OAR sparing achievable through strategically placed static IMRT beams. Combining fixed beams with VMAT has been shown to consistently increase plan quality by improving OAR dosimetry in various clinical scenarios[8-13]. Despite these dosimetric advantages, the conventional hybrid planning process typically requires the sequential optimization of two separate treatment plans, which complicates the workflow, restricts the theoretical optimization space, and can be exceedingly time-consuming for routine clinical implementation.

RapidArc Dynamic (RAD, Varian Medical Systems, Palo Alto, California, USA) represents a significant evolution in rotational therapy designed to integrate the benefits of hybrid planning strategy into a single, cohesive framework[14]. RAD combines dynamic arc delivery with user-elected static angle modulated ports (STAMPs) using a single, simultaneous, GPU-accelerated optimization algorithm. Furthermore, RAD addresses the limitation of static collimator angle against variable target projection shape during rotation by incorporating dynamic collimator rotation during arc delivery, which enhances multileaf collimator (MLC) utilization efficiency and increases the modulation capabilities of the treatment plan. Recent dosimetric evaluations have demonstrated that RAD offers superior OAR sparing and improved dose conformity across multiple anatomical sites, including lung stereotactic body radiation therapy (SBRT), without compromising target coverage[15-18]. However, a major ongoing challenge in the clinical implementation of RAD is determining the optimal configuration of STAMPs, which currently requires extensive customization based on individual patient anatomy and planner experience. To fully harness the advanced modulation capabilities of RAD, there is a critical need to transition away from manual or template-based port selection.

This study aims to develop an automated framework for optimal STAMPs selection specifically tailored for lung radiation therapy. We introduce a novel STAMP dose factor (SDF) for each candidate port direction, computed by integrating dose contributions to the target volume, OARs, and surrounding normal tissues along candidate beam paths. To account for the combined dosimetric effects of multiple ports, an additional constraint based on a spring-coupled mass model is introduced to quantify STAMP angular dispersion. By summing the SDF and the dispersion term to derive a multi-port loss (MPL) function, the optimal STAMP angle set is systematically determined using a greedy optimization algorithm. RAD plans are compared to clinical IMRT/VMAT plans to assess key dosimetric endpoints. The proposed framework could streamline the planning workflow and facilitates the clinical adoption of RAD for lung radiation therapy.

# 2. Materials and Methods

## 2.1 Patient Selection

Twenty-one lung cancer patients were retrospectively included in this study under Institutional Review Board (IRB) approval. All patients were prescribed a total dose of 60 Gy delivered in 30 fractions (2 Gy per fraction) using a single-energy 6 MV photon beam. Within the cohort, 15 patients were treated with VMAT and 6 patients were treated with IMRT. The original clinical plans were manually generated by qualified dosimetrists using the Eclipse treatment planning system (TPS) (Varian Medical Systems, Palo Alto, CA) in accordance with attending prescribed clinical dose constraints. These plans were subsequently evaluated and approved by board-certified radiation oncologists and medical physicists prior to clinical treatment delivery.

## 2.2 Automatic Static Angle Modulated Ports (STAMPs) Configuration

To determine the optimal STAMP configuration, we defined a STAMP dose factor (SDF) to quantify the dosimetric efficiency of each candidate port angle. The SDF characterizes the geometric and dosimetric relationship between the planning target volume (PTV), organs at risk (OARs), and surrounding normal tissue for a given beam orientation. Candidate port angles were evaluated in the non-coplanar beam space parameterized by gantry angle $\theta$ and couch angle $\phi$.

For each candidate port orientation $(\theta, \phi)$, a beam’s-eye-view projection was generated, and the beam profile was traced along the corresponding beam path. The integrated dose contributions to the PTV, OARs, and normal tissue were then estimated along that path. Primary beam attenuation and lung tissue inhomogeneity were modeled using a pencil beam algorithm. To maintain computational efficiency during beam angle optimization, scattered dose was neglected.

The SDF was then calculated as

$$SDF(\theta, \phi) = \frac{\sum_{OAR_i} w_i \times d_i(\theta, \phi) + w_{NT} \times d_{NT}(\theta, \phi) + w_{PTV} \times d_{PTV}(\theta, \phi)}{d_{PTV}(\theta, \phi) + d_{\delta}}$$

where $d_i(\theta, \phi)$ denotes the integrated dose deposited in the $i$-th OAR along the beam direction, $d_{NT}(\theta, \phi)$ is the dose deposited in normal tissue excluding the OARs and PTV, and $d_{PTV}(\theta, \phi)$ is the dose deposited in the PTV. The weighting factors $w_i$, $w_{NT}$, and $w_{PTV}$ represent the relative importance assigned to the corresponding anatomical structures, following our previous work[19]. The term $d_\delta$ is a light regularization constant introduced to prevent numerical instability when the PTV dose contribution is close to zero. A higher SDF indicates that a greater proportion of dose is deposited in normal tissue and OARs relative to the PTV to achieve the prescribed target dose; therefore, lower SDF values are preferred.

To account for the combined effects of multiple STAMPs, a multi-port loss (MPL) function was defined to evaluate candidate beam configurations. Given a fixed number of ports $N$, the optimal set of beam orientations was determined by minimizing the MPL. $N$ is set to 7 in this study.

The MPL is defined as

$$MPL(N) = \sum_{n=1}^{N} SDF(\theta_n, \phi_n) + \sum_{n \neq m} \frac{k}{1 - \cos(\gamma_{nm}) + \delta}$$

where the first term represents the cumulative dosimetric efficiency of individual ports, and the second term introduces a regularization penalty to enforce angular separation between beam orientations. Here, $k$ is a weighting parameter that controls the contribution of the angular separation term, and $\delta$ is a small regularization constant introduced to prevent numerical instability when two beam directions become nearly collinear. The quantity $\gamma_{nm}$ denotes the angular separation between two beam orientations defined by $(\theta_n, \phi_n)$ and $(\theta_m, \phi_m)$. The parameter $k$ was set to 0.8 and $\delta$ is set to 0.04 based on based on empirical tuning to balance beam separation and dosimetric efficiency[19].

The MPL was minimized using a greedy optimization strategy. At each iteration, the beam orientation corresponding to the minimum value of the objective function was selected and added to the set of candidate beams. This process was repeated until the predefined number of ports was reached.

The workflow of the optimal STAMP selection process is illustrated in Figure 1. Patient CT images and structure set contours were used to compute SDF values for candidate port orientations, which were visualized using a Mollweide projection. In this study, only coplanar STAMPs were considered; therefore, the coplanar SDF map ($\phi = 0$) was used as the candidate space for MPL optimization. The optimized STAMP configurations were subsequently entered in the arc tool, then plans were manually optimized and compared with clinically approved reference plans.

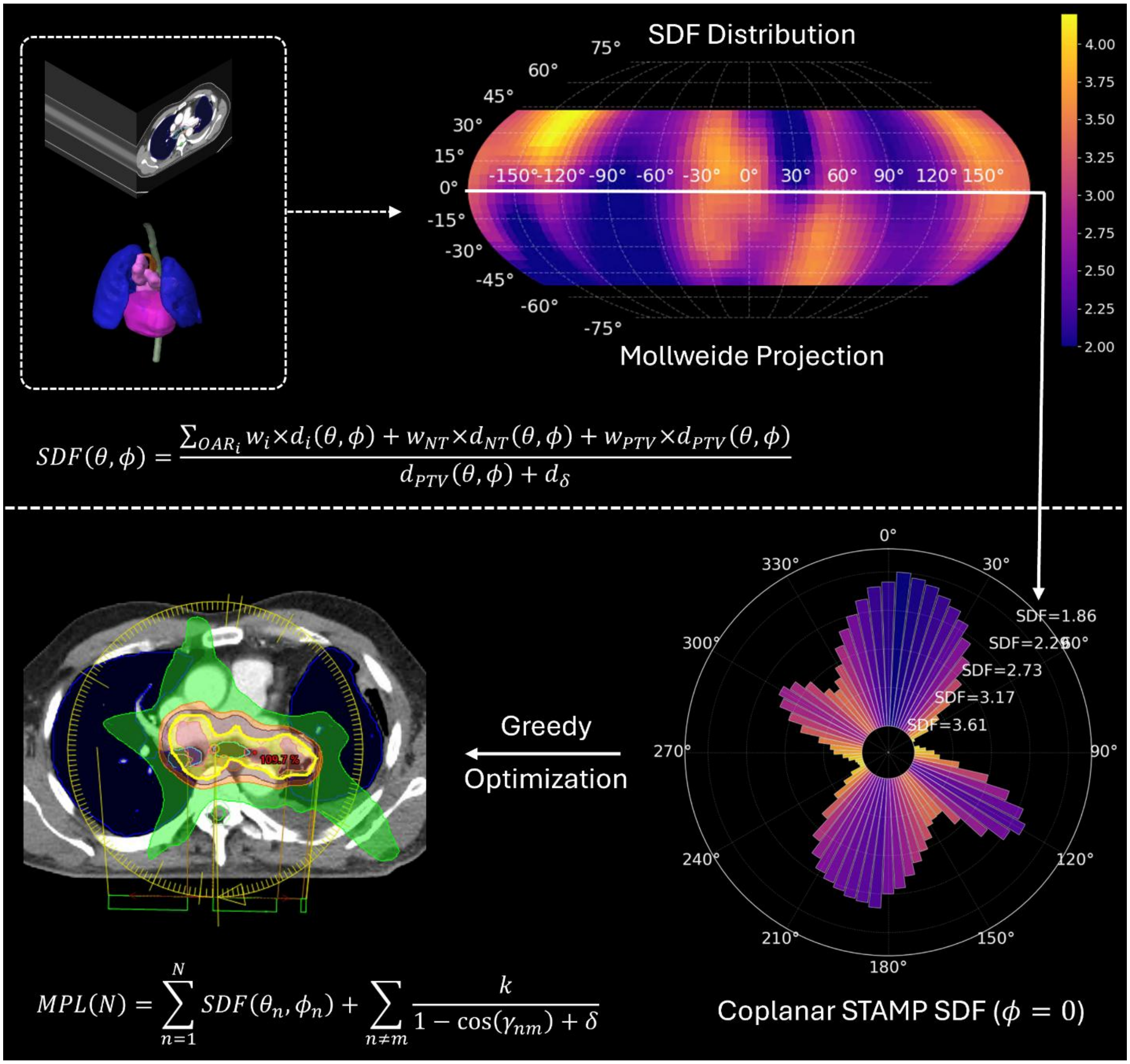

Figure 1. Workflow of automated STAMP configuration for RAD planning

## 2.3 Experiments

### 2.3.1 Plan generation

Using Eclipse Scripting API (ESAPI), direct interaction with the clinical treatment planning system was achieved, enabling extraction of the CT images, structure sets, and isocenter information for each patient. These data were used to compute the SDF map and determine the optimal STAMP configuration.

For each patient, a single full arc was initialized, and the selected STAMPs were incorporated into the arc. Collimator was set to automatically optimized. Following beam configuration, all plans were manually optimized within the treatment planning system by one qualified medical physicist. For RAD planning, STAMP weightings can be adjusted using the dominance setting: *arc dominant* (−2), *arc* (−1), *balanced* (0), *static* (+1), and *static dominant* (+2). The number of additional MLC control points (CPs) incorporated into STAMP varies with this setting, ranging from only two additional CPs per static gantry position to a maximum of 51 CPs. This parameter was investigated by generating a set of five plans per patient, corresponding to each dominance setting. For comparison purpose, two additional RAD plans were created: one with equal spaced STAMPs (180, 130, 80, 30, 330, 280, 230) and one with manually selected STAMPs.

### 2.3.2 Plan Evaluation

The RAD plans generated were evaluated for plan quality through comparison with clinically approved plans. All treatment plans were normalized such that at least 95% of the planning target volume (PTV) received 100% of the prescribed dose, ensuring consistent target coverage across all plan groups.

Clinically relevant dosimetric endpoints were extracted for quantitative and statistical analysis. These included lung dose metrics, specifically the volume receiving ≥20 Gy (Lung V20Gy, %), and mean lung dose (Lung Dmean, Gy). Cardiac parameters included the volume receiving ≥5 Gy (Heart V5Gy, %), the mean heart dose (Heart Dmean, Gy) and the maximum heart dose (Heart Dmax, Gy). Additional organs-at-risk (OAR) metrics included the mean esophageal dose (Esophagus Dmean, Gy) and the maximum spinal cord dose (Cord Dmax, Gy).

Plan quality was further evaluated using conformity[20] and homogeneity[21] indices. The Conformity Index (CI) was calculated to assess the degree of dose conformity to the target volume. The Homogeneity Index (HI) was calculated to evaluate dose uniformity within the target. The mathematical definitions of CI and HI are provided below:

$$CI = \frac{V_{Pre}}{V_{PTV}}$$

$$HI = \frac{D_2 - D_{98}}{D_{pre}}$$

where $V_{Pre}$ represents the volume covered by the prescription dose, while $V_{PTV}$ denotes the planning target volume. $D_2$ and $D_{98}$ correspond to the doses received by 2% and 98% of the target volume, respectively, and $D_{pre}$ refers to the prescription dose.

MU between plan groups were recorded and compared to assess delivery efficiency. Clinical plan and RAD plan were simulated for delivery to estimate machine delivery time using PlanDeliverySimulator (Varian Medical System, Medical Affairs). Inter-group differences were assessed using the non-parametric Wilcoxon signed-rank test. A p-value of less than 0.05 was considered statistically significant.

# 3. Results

The SDF calculation and MPL optimization were performed on a Varian research workstation equipped with an Intel® Xeon® W5-2455X processor (12 cores, 3.19 GHz), 64 GB RAM, and NVIDIA RTX A5000 and NVIDIA T400 GPUs. The average port configuration time was $1.31(\pm 0.31)$s per patient, indicating high computational efficiency and enabling near real-time port configuration during the planning process.

Example patient cases with corresponding SDF distributions are shown in Figure 2. All plans visualized were generated using the *balanced (0)* STAMP weighting configuration. The SDF maps demonstrate strong angular dependence, with distinct low-value regions indicating favorable beam orientations that minimize dose deposition in lung and other critical structures.

The selected STAMP beam angles (yellow markers) are well aligned with these low-SDF regions, confirming that the proposed optimization framework effectively identifies dosimetrically efficient beam directions. In the resulting dose distributions, the low- and intermediate-dose regions (e.g., 20 Gy isodose) are redistributed away from the lung and preferentially deposited in surrounding non-critical normal tissues. This results in reduced low-dose exposure to the lungs while preserving target coverage. Moreover, PTV coverage remains conformal across all cases which is often hard to achieve by IMRT plans, indicating that the improved normal tissue sparing does not compromise target dose delivery. These results demonstrate that the proposed STAMP optimization approach achieves a favorable balance between target coverage and normal tissue sparing.

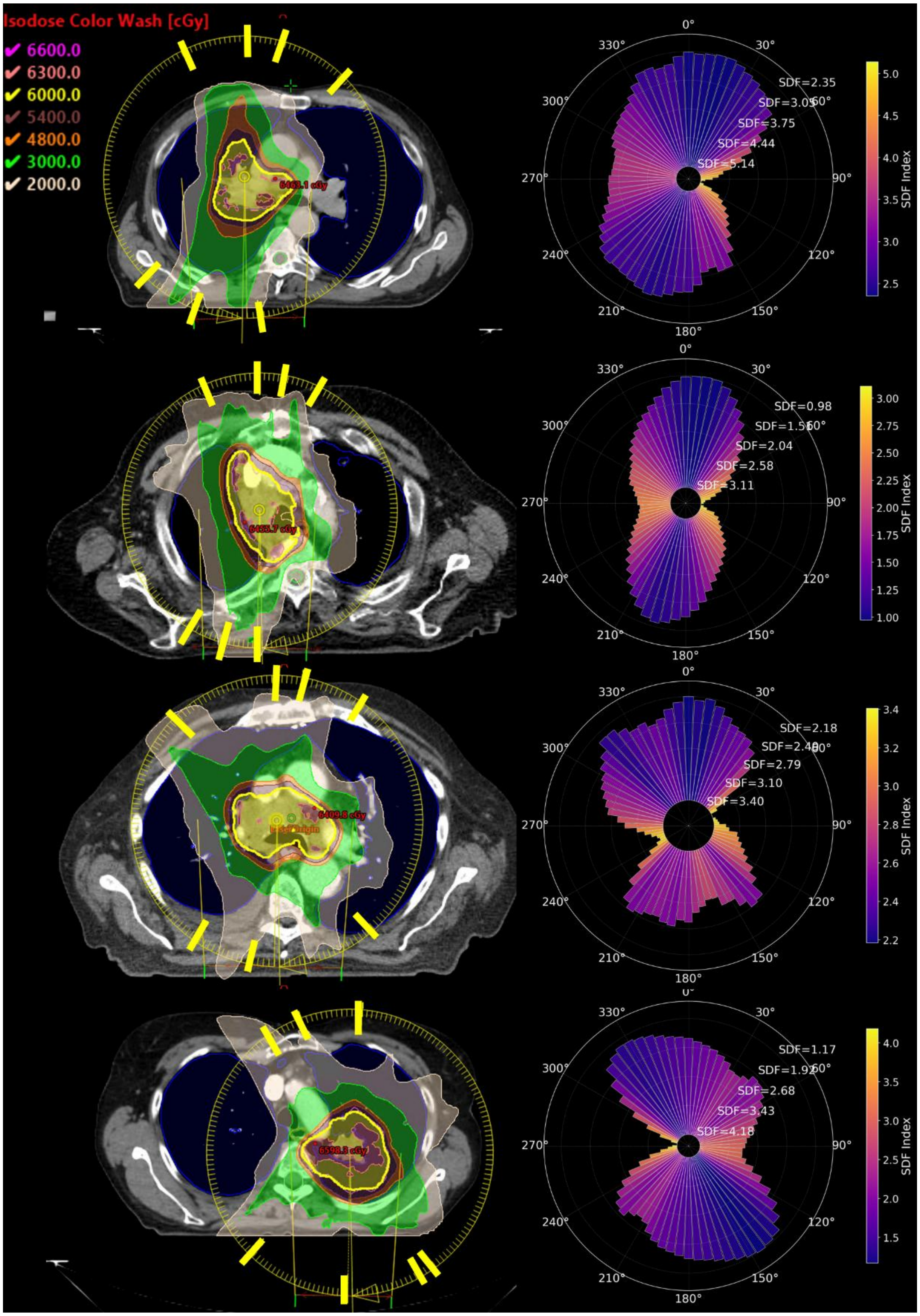

Figure 2. Three representative patient cases illustrating the relationship between SDF distributions and optimized STAMP beam selection. Left panels show axial dose distributions with isodose lines overlaid on CT images, where yellow markers indicate selected STAMP beam orientations. Right

panels show corresponding SDF distributions visualized in polar coordinates for the coplanar case ($\phi = 0$), with lower values (longer bar) indicating more favorable beam directions.

Dosimetric and delivery efficiency comparisons between the clinical plans and RAD plans with different dominance settings are summarized in Table 1 and illustrated in Figure 3. Across all RAD settings, target coverage metrics remained comparable to the clinical plans. The PTV conformity index was similar between the clinical plans and all RAD plans, with a mean value of 1.06 ± 0.10 for clinical plans and 1.03 ± 0.04 for each RAD group. The PTV homogeneity index was slightly higher in the RAD plans, although only the P(−2) group reached statistical significance compared with the clinical plans.

RAD plans demonstrated lower lung V20Gy than clinical plans across all dominance settings. The clinical plans had a mean lung V20Gy of 22.41 ± 7.83%, whereas RAD plans ranged from 20.92 ± 7.57% to 21.70 ± 7.36%, with all RAD groups showing statistically significant reductions. Lung mean dose was similar across groups, with only the P(−2) group showing a statistically significant increase compared with the clinical plans.

For cardiac dose metrics, RAD plans showed reduced heart V5Gy compared with clinical plans across all dominance settings. Heart V5Gy decreased from 28.60 ± 23.26% in the clinical plans to 25.18–25.72% in the RAD plans, and all differences were statistically significant. Heart mean dose was slightly lower in RAD plans, with only the P(−2) group reaching statistical significance. In contrast, heart maximum dose was modestly higher in all RAD groups compared with clinical plans.

Esophageal mean dose was comparable between clinical and RAD plans, with no statistically significant differences observed across dominance settings. Spinal cord maximum dose was consistently reduced in all RAD plans, decreasing from 33.79 ± 9.37 Gy in the clinical plans to approximately 30.37–30.75 Gy across RAD groups, with all reductions reaching statistical significance.

For delivery efficiency, RAD plans substantially shortened treatment delivery time across all dominance settings compared with clinical plans due to the fact all RAD plans are one arc configuration while clinical plans have up to four arcs. Monitor units were reduced in the arc-dominant and balanced settings but increased in the static-dominant settings, reflecting the tradeoff between arc and static-field contributions. Overall, RAD planning improved delivery efficiency, with the greatest time savings observed in the arc-dominant configurations while maintaining dosimetric performance.

Compared with clinical plans, RAD plans with manually selected or equally spaced STAMPs has lower heart V5Gy and lower spinal cord maximum dose. Heart V5Gy decreased from 28.60±23.26 in the clinical plans to 25.84±23.38 and 25.80±22.87 in the manually selected and equally spaced groups, respectively. Maximum heart does was modestly higher in both groups. Lung V20Gy was significantly lower for manually selected STAMPs. Neither group showed a statistically significant difference in lung mean dose, heart mean dose, esophageal mean dose, PTV conformity, or PTV homogeneity. For delivery efficiency, both groups had significantly shorter treatment delivery time than clinical plans. Mean delivery time decreased from 212.40±85.36 s for clinical plans to 161.57±2.86 s for manually selected STAMPs and 162.49±3.26 s for equally spaced STAMPs. Monitor units were significantly higher in both groups, increasing from 761.03±240.97 MU for clinical plans to 899.47±80.29 MU and 924.02±87.18 MU, respectively. Compared to manually selected and equally spaced RAD plans, predicted STAMP RAD plans (p2) improved lung V20Gy by 0.5% and 1.2% respectively, indicating the efficacy of STAMP navigation.

Figure 3 demonstrates similar distribution patterns across the RAD dominance settings, with substantial overlap among P(−2), P(−1), P(0), P(1), and P(2). Overall, RAD planning maintained comparable target conformity and homogeneity while reducing lung V20Gy, heart V5Gy, and spinal cord maximum dose relative to clinical plans, with limited tradeoffs including modest increases in heart maximum dose and, in select settings, lung mean dose or PTV HI.

Table 1. Dosimetric and delivery efficiency comparison between clinical plans and RAD plans with different dominance settings and STAMP selection strategies

| | Clinical | P (-2) | P (-1) | P (0) | P (1) | P (2) | Manually selected STAMPs | Equally spaced STAMPs |
|---|---|---|---|---|---|---|---|---|
| Lung V20Gy (%) | 22.41±7.83 | 21.70±7.36* | 21.48±7.47* | 21.31±7.55* | 21.00±7.60* | 20.92±7.57* | 21.41±7.58* | 22.11±7.61 |
| Lung Dmean (Gy) | 12.64±3.34 | 13.03±3.41* | 12.87±3.40 | 12.78±3.43 | 12.60±3.44 | 12.54±3.44 | 12.58±3.45 | 12.90±3.37 |
| Heart Dmean (Gy) | 6.40±5.13 | 6.13±5.22* | 6.23±5.34 | 6.28±5.37 | 6.25±5.40 | 6.23±5.37 | 6.35±5.68 | 6.25±5.41 |
| Heart Dmax (Gy) | 52.41±21.69 | 54.05±22.80* | 53.67±22.63* | 53.52±22.56* | 53.36±22.55* | 53.47±22.53* | 53.50±22.51* | 53.73±22.71* |
| Heart V5Gy (%) | 28.60±23.26 | 25.18±21.99* | 25.61±22.77* | 25.72±23.05* | 25.36±22.81* | 25.30±22.97* | 25.84±23.38* | 25.80±22.87* |
| Esophagus Dmean (Gy) | 20.37±7.12 | 21.05±7.58 | 20.87±7.65 | 20.82±7.62 | 20.61±7.56 | 20.56±7.56 | 20.67±7.60 | 20.53±7.52 |
| Cord Dmax (Gy) | 33.79±9.37 | 30.74±8.91* | 30.37±8.69* | 30.71±8.78* | 30.64±8.57* | 30.75±8.65* | 28.64±9.17* | 28.83±9.25* |
| PTV CI | 1.06±0.10 | 1.03±0.04 | 1.03±0.04 | 1.03±0.04 | 1.03±0.04 | 1.03±0.04 | 1.03±0.03 | 1.02±0.03 |
| PTV HI | 0.08±0.05 | 0.10±0.03* | 0.10±0.03 | 0.09±0.03 | 0.09±0.03 | 0.09±0.03 | 0.09±0.03 | 0.09±0.03 |
| Monitor Unit | 761.03±240.97 | 678.81±67.58 | 659.35±75.25 | 687.52±74.73 | 827.35±80.73 | 910.70±81.28* | 899.47±80.29* | 924.02±87.18* |
| Delivery Time (s) | 212.40±85.36 | 79.82±5.05* | 97.16±3.32* | 118.20±2.91* | 140.73±2.96* | 160.75±2.89* | 161.57±2.86* | 162.49±3.26* |

*: $p<0.05$ compared with Clinical plans; P (-2): *arc dominant* (−2) RAD plans; P (-1): *arc* (−1) RAD plans; P (0): *balanced* (0) RAD plans; P (1): *static* (+1) RAD plans; P (2): *static dominant* (+2) RAD plans.

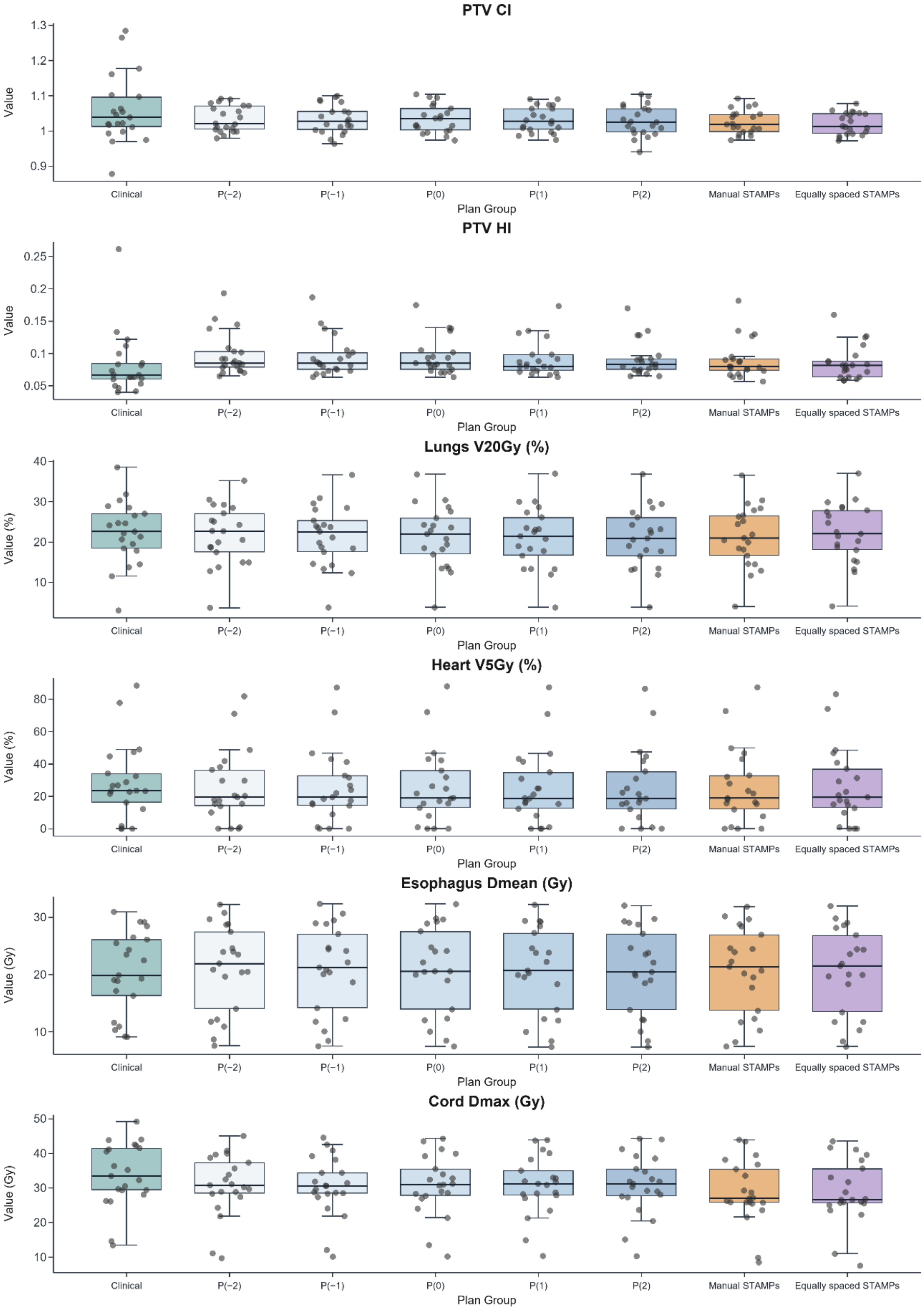

Figure 3. Distribution of dosimetric and target coverage metrics across treatment plan groups. Box-and-whisker plots compare the clinical plan with RAD plan groups: P (-2): *arc dominant* (−2)

RAD plans; P (-1): *arc* (−1) RAD plans; P (0): *balanced* (0) RAD plans; P (1): *static* (+1) RAD plans; P (2): *static dominant* (+2) RAD plans. The plots also include RAD plans with manually selected and equally spaced STAMPs. Each point represents an individual plan, boxes indicate the interquartile range with median values, and whiskers show the data range excluding outliers.

Representative dose distributions are shown in Figure 4. Compared with the clinical reference plan, the RAD plans exhibit improved dose conformity to the PTV, with a more compact high-dose region and sharper dose fall-off outside the target. Notably, there is a clear reduction in low- and intermediate-dose spread within the bilateral lungs, consistent with the observed improvements in Lung V20. Furthermore, reduced isodose penetration into the esophagus and spinal cord regions is evident, indicating improved sparing of these critical structures. Variations across dominance settings demonstrate the flexibility of the approach in balancing target coverage and OAR sparing, while maintaining overall plan robustness.

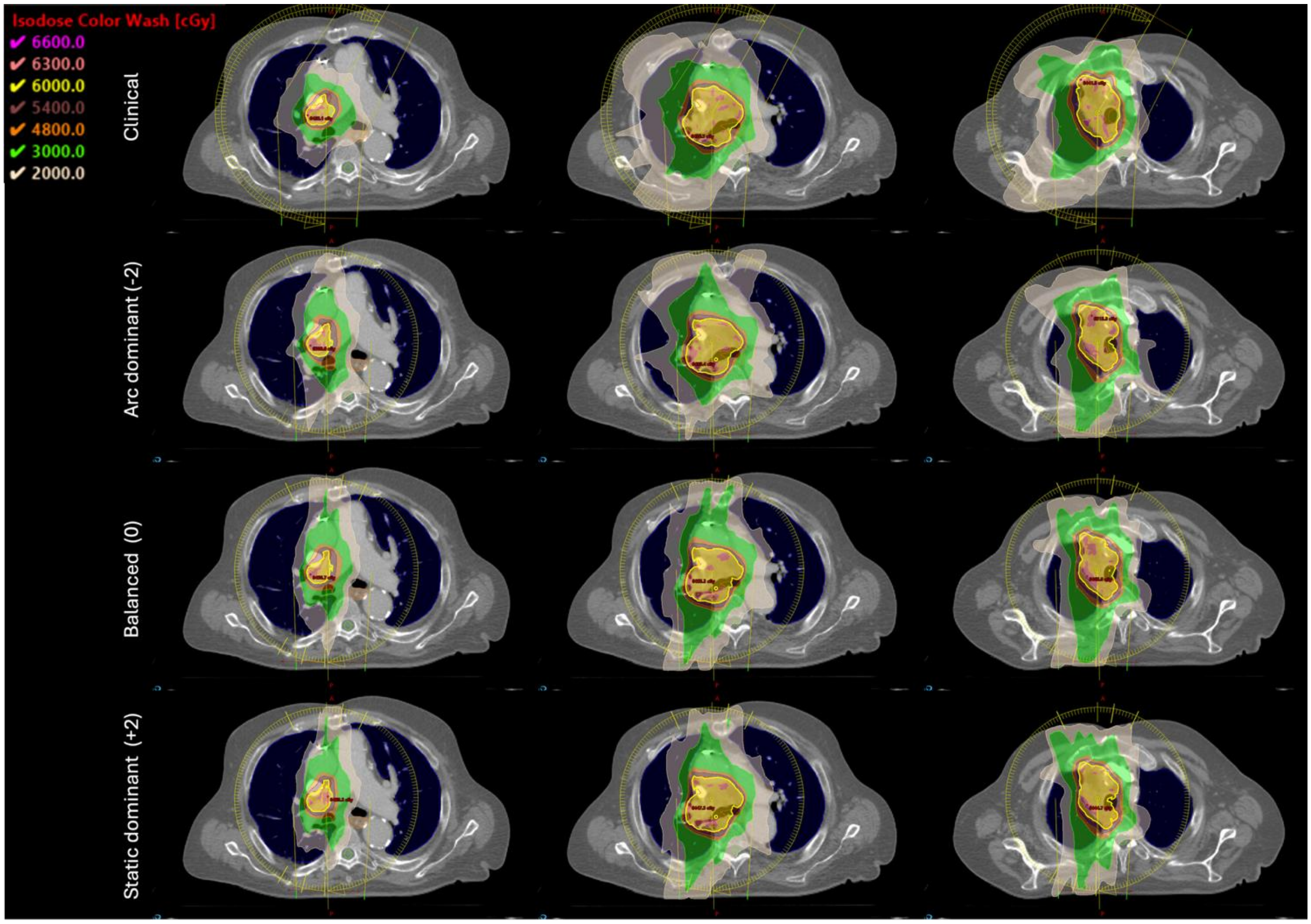

Figure 4. Isodose comparison between the clinical reference VMAT plan and RAD plans optimized with intelligent STAMP configurations under varying dominance configurations. Red contour: planning target volume; orange contour: esophagus; green contour: cord.

# 4. Discussion

RapidArc Dynamic (RAD) represents a promising evolution of modern radiation therapy by integrating the strengths of IMRT and VMAT within a unified optimization framework. By combining dynamic arc delivery with STAMPs, RAD introduces additional degrees of freedom for dose modulation without substantially increasing treatment delivery complexity. However, the clinical implementation of RAD remains at early stage, and the optimal configuration of STAMPs remains underexplored. In current practice, port selection and dominance settings are often determined empirically, and their impact on plan quality is not yet well understood.

In this study, we investigated this problem by developing an automated framework for STAMP configuration in lung radiotherapy. The proposed method provides a structured approach to evaluate candidate port orientations based on a physics-informed metric. By defining the STAMP dose factor (SDF) as a measure of relative dose efficiency and incorporating it into a multi-port loss (MPL) formulation, the method enables systematic ranking and selection of beam directions. A key advantage of the proposed framework is its computational efficiency. The STAMP configuration process was completed in approximately 1.31 (±0.31) seconds per patient, enabling near real-time evaluation of candidate beam sets. This efficiency makes the approach practical for clinical use, particularly as a decision-support tool during the planning process. Rather than replacing planner expertise, the method can assist in identifying candidate beam configurations that may otherwise require extensive manual trial-and-error.

Dosimetric evaluation demonstrated that RAD plans generated using the proposed STAMP configurations achieved improved conformity and comparable or improved OAR sparing relative to clinically approved IMRT/VMAT plans. These improvements are consistent with the underlying design of the SDF metric, which favors beam orientations that minimize dose deposition along paths traversing critical structures. Importantly, these gains were achieved without compromising target coverage, and dose homogeneity remained within clinically acceptable limits. The influence of the STAMP dominance setting was also explored. While variations in dominance settings resulted in observable differences in plan quality, the overall impact was secondary compared to port orientation selection. Despite the substantial variation in the number of control points associated with different dominance settings, the results suggest that geometric beam placement plays a more dominant role in determining plan quality. The dominance parameter therefore serves as a secondary tuning factor, allowing planners to adjust the balance between modulation complexity and dosimetric trade-offs.

Several limitations of this study should be acknowledged. First, the analysis was performed on a small patient cohort and limited to lung cancer cases, which may limit the generalizability of the findings to other treatment sites. In addition, the current framework assumes a fixed number of ports and a single full-arc delivery. While this provides a controlled setting for evaluating the proposed approach, it does not fully capture the broader exploration space available in RAD planning. Future investigations may explore adaptive selection of port number and alternative delivery strategies, which could improve plan quality even further.

## 5. Conclusion

In this study, an automated STAMP configuration optimization framework for RAD planning was developed for lung radiation therapy. The proposed method enables rapid and practical beam configuration in near real time, improving clinical efficiency and providing guidance for treatment planning. This approach has the potential to facilitate and accelerate the clinical implementation of RAD.